\documentclass[final,5p,times,twocolumn]{elsarticle}
\usepackage{amssymb}
\usepackage{mathrsfs}
\usepackage{amssymb}
\usepackage{graphicx}
\usepackage{subfigure}
\usepackage{epstopdf}
\usepackage{dcolumn}
\usepackage{bm}
\usepackage{amsmath}
\usepackage{latexsym}
\usepackage{lineno}

\journal{Optics Communications}

\begin{document}

\begin{frontmatter}


\title{ Simulation of long-distance propagation of spaceborne laser filaments}

\author[1]{ZhiFang Feng}
\author[1]{KaiTai Yang}
\author{Xun Liu\textsuperscript{b,*}}
\author[3]{Ting Hao}
\author[2]{Wei Li}
\author{Yuan Liu\textsuperscript{a,**}}

\address[1]{College of Applied Science, Taiyuan University of Science and Technology, Shanxi Center of Technology Innovation for Light Manipulations and Applications,
Taiyuan 030024, China}
\address[2]{China Academy of Space Technology, Beijing Institute of Space Mechanics and
Electricity, Beijing, 100094, China}
\address[3]{Shanxi University of Electronic Science and Technology, Linfen, 041000, China
\\
$^*$Corresponding author: $liuxun\_laby@163.com$
$^{\ast\ast}$Corresponding author: $2012006@tyust.edu.cn$}


\begin{abstract}
Based on the application requirements of spaceborne filament-based LIDAR, through full-link simulation design, the propagation of intense femtosecond laser beams from an Earth orbit of $400$ km to the ground was achieved. By regulating parameters of the laser pulse, filaments were generated at different positions near the ground in the troposphere, and the characteristics of the filaments were analyzed in detail. The results show that, with increasing input power, the starting position of filament gradually moves away from the ground, the peak laser intensity increases monotonically, but the maximum plasma density first increases and then decreases. The modulation effect of pulse width on the starting position of the filament is more pronounced for fixed input energy than for fixed input power. However, under the conditions of fixed power, the maximum plasma density significantly increases with increasing pulse duration, and the supercontinuum spectra excited by filaments at different pulse durations cover the entire visible range. Additionally, as the beam radius increases, the starting position of the filament first approaches and then moves away from the light source, which is quantitatively explained in terms of peak intensity, peak plasma density, and energy fluence. This study provides an important theoretical foundation for space-based LIDAR monitoring of the atmospheric environment.

\end{abstract}


\end{frontmatter}


\section{Introduction}

When the peak power of a laser pulse in air exceeds the critical value for
self-focusing ($3$ GW at $\lambda =800$ nm ), the beam will collapse into a
intense localized light channel with the diameter of $0.1\sim 1$ mm, which
is called an optical filament \cite{Report2007}. The propagation of the filament relies on the
dynamic competition between the Kerr self-focusing and the defocusing
induced by the ionization with a low density plasma ($10^{15}\sim 10^{17}$ cm%
$^{-3}$). Femtosecond laser filamentation has opened new perspectives in
atmospheric science. For example, controlling the atmospheric processes related to weather \cite{OL2002}, using white-light lidar to monitor key
trace constituents and pollutants \cite{Science2003,APB2006,APB2009}, laser-induced water condensation\cite{NP2010,OL2012}, THz
radiation generation \cite{PRL2007,NPTHZ}, etc.

Toward the atmospheric remote sensing application, It is very important to
explore the long-distance propagation of the femtosecond laser filamentation
in the variety of complicated environments, including cloud, fog, aerosol,
rain and the atmospheric turbulence, etc \cite{PRL2004,laser2025,Ju2019,LIU2022,Feng2023}. Since Braun \cite{OL1995} et al. observed the
self-guided propagation of intense femtosecond laser pulses in air, the
generation of long-distance filaments has attracted much attention. While,
most research focused on the transmission of intense laser beam in a
homogeneous atmosphere near the ground. With the increasing application of
femtosecond laser filaments in LIDAR, the vertical propagation of
femtosecond pulses from the ground to high altitude have been explored. In
2003, the Teramobile group observed the filamentaion was generated by the
vertical propagate of high-power femtosecond pulses and emitted a
supercontinuum from the ultraviolet to the infrared. The linear absorption
spectra of some molecules, such as water (humidity) and ozone, are measured
by filament LIDAR in the atmospheric environment at detection heights
ranging from several kilometers to tens of kilometers \cite{Science2003}. In
2005, the group investigated the propagation characteristics of femtosecond
laser filaments in clouds and fog, and the significant applications of
filament LIDAR in atmospheric environmental monitoring \cite{JOSAB2005}.
In 2007, B{\'{e}}jot \emph{et al} \cite{APL2007} shot vertically high-power
laser pulses into the upper atmosphere, and observed that filaments could be
transmitted to the stratosphere above $20$ km from the backscattered signals
of supercontinuum radiation induced by the filaments. Then, a similar LIDAR
system was successfully developed by Wuhan Institute of Physics and
Mathematics, Chinese Academy of Sciences, and the absorption spectra of
oxygen in the atmosphere were detected in the range of $685\sim 694$ nm and $%
759\sim 769$ nm \cite{Zhang2008,Yue2010}. The above-mentioned research are all carried
out in a ground-based manner. However, with the rapid development of space
photo-electric technology and ultrafast laser technology, space-based laser
technology has also gradually developed \cite{Spaceborne2025}. In 2016, the proof-of-concept of
space-borne laser filamentation for atmospheric remote sensing was presented
by ESA group \cite{LPR2016}. They numerically simulated intense laser pulse propagation
from a $400$ km altitude towards the ground. The filaments are generated
ranging from $45$ km to ground by changing the initial beam characteristics,
and the white light supercontinuum extended from $0.35$ $\mu m$ to $1.1$ $%
\mu m$. The theoretical calculations in this work are highly challenging and
provide an important theoretical basis for spaceborne filament-based LIDAR
monitoring of the atmospheric environment.

In this paper, based on the theoretical proof-of-concept of spaceborne laser
filamentation, we also realize the numerical simulation of intense
femtosecond laser pulse propagation from a $400$ km altitude towards the
ground. By tuning the parameters of laser pulses, the filaments are produced
at different positions in the troposphere near $10$ km, and the
characteristics of the filament are specifically analyzed. To detected
atmospheric pollutant components in these regions, filament-induced
supercontinuum spectroscopy are obtained. Spaceborne laser filamentation
might offer attractive applications for atmospheric science and atmospheric
chemistry. The propagation theory of Spaceborne filament may provide new
ideas and methods for space-based LIDAR monitoring of the atmospheric
environment.

\section{Numerical simulations}

\subsection{The propagation equation in a stratified atmosphere}

\label{model}

\bigskip

When a femtosecond Gaussian beam is focused by a lens with a focal length of
$f$, the initial laser pulse can be described as

\begin{equation}
\varepsilon \left( r,t,z=0\right) =\varepsilon _{0}\exp \left( -\frac{r^{2}}{%
2R_{0}^{2}}-\frac{t^{2}}{\tau _{0}^{2}}\right) \times \exp (-i\frac{%
k_{0}r^{2}}{2f}),  \label{input}
\end{equation}%
where $\varepsilon _{0},R_{0}$ and $\tau _{0}$ are the initial electric
field amplitude, the beam radius and the pulse duration, respectively.

The propagation of the intense femtosecond pulse over ultra-long distances
in the atmosphere can still be simulated numerically through the evolution
of the linearly polarized electric field $\varepsilon \left( r,t,z\right) $.
Under the slow varying envelope approximation, using the cylindrical
symmetry around the propagation axis $z$, and introducing a delay reference
frame moving at the group velocity $v_{g}=c$ ($c$ is the light speed in
vacuum), $\tau =t-z/v_{g}$, the evolution equation of the laser electric
field with propagation distance (i.e. nonlinear Schr\"{o}dinger (NLS)
equation) can be written as

\begin{eqnarray}
\frac{\partial \varepsilon }{\partial z} &=&\frac{i}{2k_{0}}\nabla _{\bot
}^{2}\varepsilon -i\frac{\beta _{2}}{2}\frac{\partial ^{2}\varepsilon }{%
\partial t^{2}}+ik_{0}N_{Kerr}\varepsilon  \notag \\
&&-ik_{0}\frac{\rho _{e}}{2\rho _{c}}\varepsilon -\frac{\beta _{K}}{2}%
\left\vert \varepsilon \right\vert ^{2K-2}\varepsilon ,  \label{propaeq}
\end{eqnarray}

\begin{equation}
N_{Kerr}=\frac{n_{2}}{2}\left( \left\vert \varepsilon \right\vert ^{2}+\frac{%
1}{\tau _{\kappa }}\int_{-\infty }^{t}\exp \left[ -\frac{\left( t-t^{\prime
}\right) }{\tau _{\kappa }}\right] \left\vert \varepsilon \left( t^{\prime
}\right) \right\vert ^{2}dt^{\prime }\right) ,  \label{propaeq1}
\end{equation}%
The terms on the right-hand side of equation (\ref{propaeq}) describe
respectively the beam transverse diffraction, where $\nabla _{\bot }^{2}$ is
the Laplacian operator, and $k_{0}=2\pi /\lambda _{0}$ is the wave
number of the central wavelength $\lambda _{0}=800\text{ nm}$; the group velocity dispersion with the coefficient $%
\beta _{2}=0.2\text{ fs} ^{2}/\text{cm}$; the
Kerr self-focusing effect of the laser beam, $N_{Kerr}$ can be specifically
expressed as equation (\ref{propaeq1}), which includes both instantaneous
and delayed contributions, and is generated by the intensity-dependent
nonlinear refractive index, $n_{2}=3.2\times
10^{-19}\text{ cm}^{2}/\text{W}$; the laser-induced plasma defocusing
effect, where $\rho _{e}$ is the plasma density, and $\rho _{c}$ is the
critical plasma density beyond which the laser beam can penetrate the
medium; the effect of multiphoton ionization, which leads to the loss of
laser energy, here, the multiphoton absorption (MPA) coefficient is denoted
by $\beta _{^{K}}=K\hbar \omega _{0}\sigma _{K}\rho _{at},$ where $\sigma _{K}$ is the
multiphoton ionization (MPI) coefficient, $\hbar \omega _{0}$ is the energy
of photo, $\rho _{at}$ is the density of neutral
atomic, and $K$ represents the minimal numbers of photons required to
ionize the atoms of various components in air.

For short laser pulses, free electrons are generally produced by multiphoton
ionization and tunnel ionization. When the laser peak intensity is less than
$10^{12}$ W/cm$^{2}$, only the multiphoton ionization process is considered.
In addition, for laser pulses in the range of hundreds of femtoseconds,
collision ionization also needs to be taken into account. Therefore, the
probability density equation of the plasma can be written as

\begin{equation}
\frac{\partial \rho _{e}}{\partial t}=W\rho _{at}\left( 1-\frac{\rho _{e}}{%
\rho _{at}}\right) +\frac{\sigma }{U_{i}}\rho _{e}\left\vert \varepsilon
\right\vert ^{2},  \label{plasmaden1}
\end{equation}%
where the multiphoton ionization (MPI) rate, $W=\sigma _{K}\left\vert
\varepsilon \right\vert ^{2K},$ $U_{i}$ is ionization potential of an atom or molecule, and $\sigma $
denotes the plasma absorption cross section,$\sigma=5.47\times
10^{-20}\text{ cm}^{2}$. Since the content of oxygen and
nitrogen in the atmosphere accounts for about $99\%$, the values of the
physical parameters are shown in Table 1 \cite{Report2007,PRL2004,LPR2016}.

\begin{table*}[!htb]
\caption{ Physical parameters \cite{Report2007,PRL2004,LPR2016}}
\label{tab1}\centering
\begin{tabular}{|l|l|l|l|}
\hline\hline
Parameter & Symbol & oxygen & nitrogen \\ \hline
Multiphoton absorption coefficient & $\beta _{^{K}}/\text{ cm}%
^{2K-3}/\text{W}^{1-K}$ & $3.1\times 10^{-98}$
& $3.5\times 10^{-138}$  \\
\hline
Number of photons in multiphoton absorption & $K=\left\langle U_{i}/(\hbar \omega _{0})+1\right\rangle $ & $8$ & $11$ \\ \hline
Neutral atom density & $\rho _{at}/\text{ cm}^{-3}$ & $5.4\times 10^{18}$ & $2.0\times 10^{19}$ \\ \hline
Ionization potential & $U_{i}/\text{ eV}$ & $12.063$ & $15.576$ \\ \hline\hline
\end{tabular}%
\end{table*}

\begin{figure}[tbh]
\begin{center}
\includegraphics[width=3.4 in]{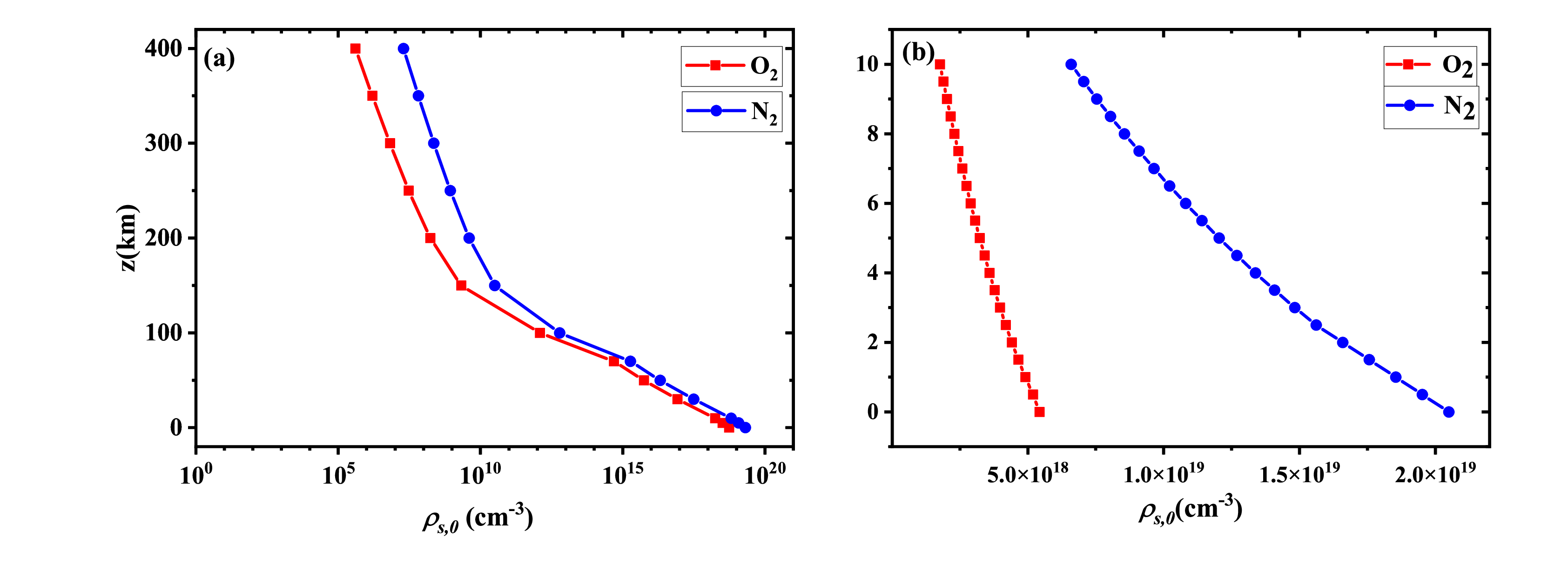}
\end{center}
\par
\vspace{-0.3 in}
\caption{ Densities of oxygen and nitrogen at different altitudes. (a) From $400$ km to ground level; (b) From $10$ km to ground level. }
\label{fig1}
\end{figure}

The above parameter values are given based on sea level. Here, a vertical
propagation model of ultrashort laser pulses from orbit to the ground is
adopted, where some parameters, such as the nonlinear refractive index
coefficient $n_{2}$, multiphoton absorption coefficient $\beta _{K}$,
neutral atom density $\rho _{at}$, and plasma absorption cross-section $%
\sigma $, all vary with the density of substances (oxygen, nitrogen, etc.)
in the air \cite{LPR2016,OC2006}. The atmospheric density data come
from the NRLMSISE-00 atmospheric model of the Naval Research Laboratory
(NRL), which provides a global empirical model of the Earth's atmosphere
from the ground to the thermosphere. Data are freely available from the Community Coordinated Modeling Center (CCMC) online platform \cite{JGR2002}. We fitted the variation of density with altitude for the main atmospheric components, nitrogen (blue circles) and oxygen (red squares), as shown in Fig. \ref{fig1}(a). This result is also consistent with the literature \cite{LPR2016},
and it satisfies the isothermal model of atmospheric pressure gradient below
$10$ km, $p=p_{0}\exp
(-z/z_{p})$,(see Fig. \ref{fig1}(b)), here, the value of $z_{p}$ is different for different pressure
gradients \cite{OC2006} .

\bigskip

\subsection{The processing methods of numerical simulation}

Theoretically, it is a highly challenging task to realize numerical
calculations for the vertical propagation of strong femtosecond laser pulses
from a $400$ km Earth orbit to the ground. First, in the transmission
direction, from the laser radiation system on the satellite platform to the
target detection area, including low-density and high-density regions \cite{Liuxun2022}. In
the low-density region, the propagation of femtosecond laser pulses is
similar to free propagation in a near-vacuum environment. At this time, the
laser intensity is very low. It has been verified that even with a lower
resolution, the impact on beam transmission is very small. Therefore, the
initial step size is set relatively large, reaching the centimeter level,
and a variable step size is adopted, that is, the step size decreases with
the increase of laser intensity. In the high-density region, femtosecond
laser pulses will produce low-density plasma under certain conditions. When
the plasma density reaches above $10^{10}$ cm$^{-3}$, the spatial resolution
reaches the standard range (currently using one in ten thousand).

Secondly, for the $400$ km propagation of laser pulse, the beam waist width
of the laser pulse reaches several tens of centimeters in the transverse
space. Therefore, if the normal spatial resolution (less than $10$ $\mu $m)
is used in the radial direction, the computational cost will increase
exponentially. Here, we still adopt the method of the ESA research group
\cite{LPR2016}. When the beam width is
compressed by half its initial value after the beam propagates some
distances, the beam center resolution is improved by interpolating in the
high-frequency region and then removing the grid points with zero energy
under the premise of keeping the beam information unchanged (that is,
keeping the beam envelope shape unchanged). The total number
of radial grid points is reduced, and the spatial resolution reaches $48%
\symbol{126}80$ $\mu $m. In the Ref. \cite{LPR2016}, it has been pointed out that the typical transverse spatial
resolution is $400$ $\mu $m when the beam redius is 200 cm. Therefore,
the number of radial-grid points we adopt fully satisfies the spatial
resolution requirements. In our previous research work \cite{Liuxun2022}, the
processing of radial grid points is also described in more detail, and the
effectiveness of the simulation calculations is verified.

Finally, using the computing device 2$\times $Intel Xeon Gold 6226R
Processor, the propagation of laser pulses from a $400$ km Earth orbit to
the ground is realized through multi-core parallelism, and each set of
parameters takes about 280 hours.

\bigskip

\section{ Results and discussion}

\subsection{ Long-range propagation of spaceborne laser filaments}

\label{discussion}

According to the theoretical estimation of the ESA group \cite{LPR2016}, the linear focus can be precisely positioned at a distance
of $10$ km from the ground if the beam curvature is chosen appropriately. At
this time, the radius of the beam $R_{0}$ must be large enough to satisfy $%
z_{R}=k_{0}R_{0}^{2}>2d_{f}$ with $d_{f}=390$ km. So we can obtain $R_{0}>31$
cm. When the initial parameters are chosen appropriately, the propagation of
the beam from a $400$ km Earth orbit to the ground can be achieved.

\begin{figure}[tbh]
\begin{center}
\includegraphics[width=3.4 in]{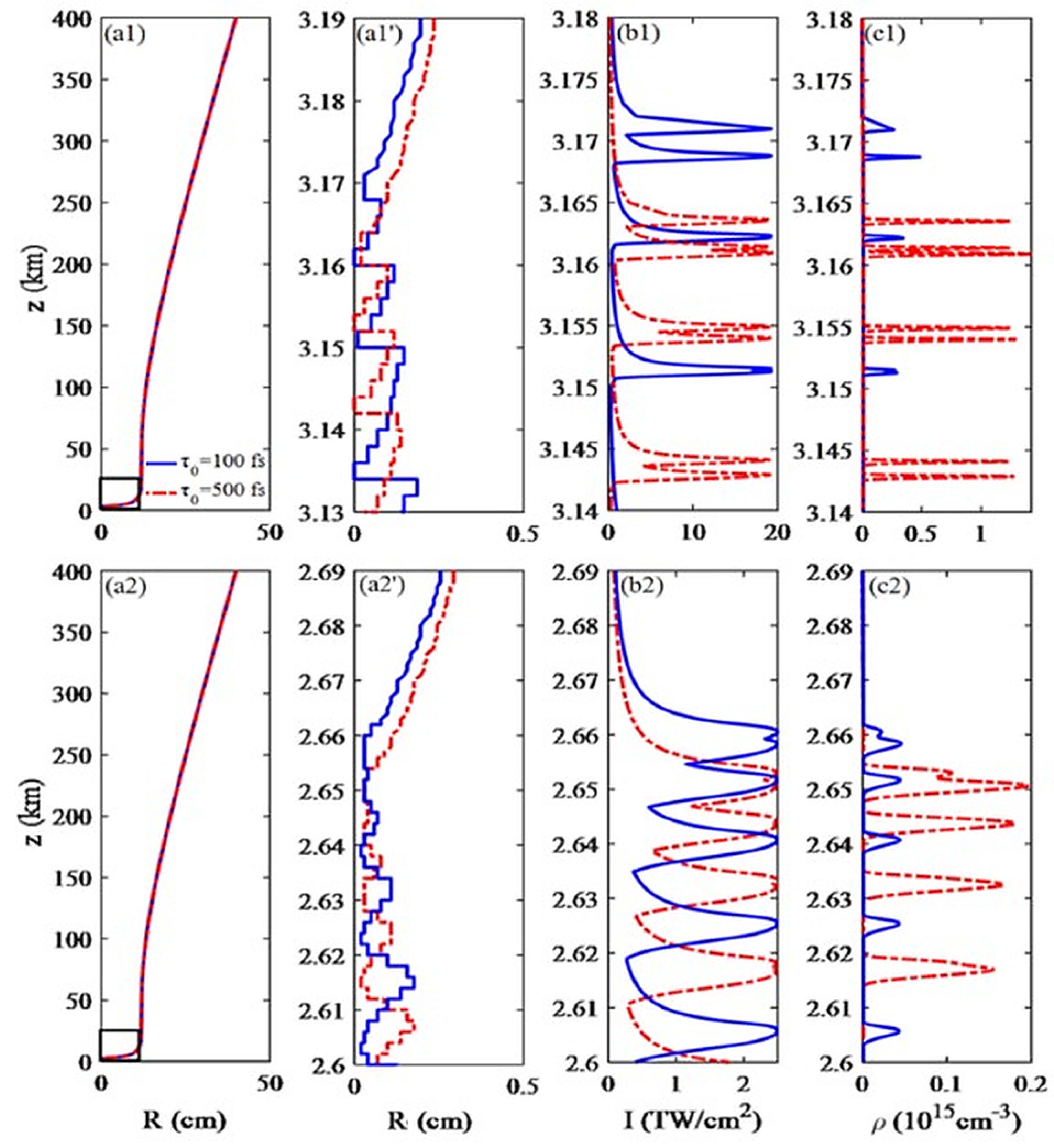}
\end{center}
\par
\vspace{-0.3 in}
\caption{ Numerical simulation results of spaceborne laser filament propagating from a $400$ km Earth orbit to the ground.(a1) and (a2) Variations of beam radius with altitude; (a1') and (a2') are magnified views of the black boxed regions in (a1) and (a2), corresponding to the beam radius within the filamentation zone.(b1), (b2) and (c1), (c2) show the evolution of laser peak intensity and peak plasma density versus altitude, respectively. The first row accounts for the oxygen component of air medium, and the second row considers the nitrogen component.}
\label{fig2}
\end{figure}

Fig. \ref{fig2} shows the evolution of beam radius, peak laser intensity, and peak
plasma density with altitude $z$ for the laser pulse duration $\tau _{0}=100$
fs (blue solid line) and $\tau _{0}=500$ fs (red dashed line) at input power
$P_{0}=66.7P_{cr}$ $=0.2$ TW and beam radius $R_{0}=40$ cm. The transparent
medium considered here is oxygen (first row) and nitrogen (second row),
which are the most abundant species in atmosphere. From Fig. \ref{fig2}(a1), it can
be seen that, under the combined effect of lens focusing and Kerr
self-focusing, the beam radius gradually decreases from $40$ cm at an
altitude of $400$ km above the Earth's orbit, until it is reduced to $1$ mm$\sim$$2$ mm at a distance of about $3.18$ km ($100$ fs) and $3.19$ km (%
$500$ fs) from the ground, as shown in the small box in Fig. \ref{fig2}(a1) and the
evolution of beam radius within this box range in Fig. \ref{fig2}(a1'). The
corresponding evolution of peak laser intensity and peak plasma density (see
\ref{fig2}(b1) and (c1)) show that filaments are formed when the laser intensity
reaches the clamping intensity, $I_{clamp}=\left( 2n_{2}\rho _{c}/\sigma
_{K}\tau _{0}\rho _{at}\right) ^{1/\left( K-1\right) }$ ($500$ fs: $%
3.91\times 10^{13}$ W/cm$^{2}$; $100$ fs: $4.92\times 10^{13}$ W/cm$^{2}$).
Due to the long-distance propagation of laser pulses undergoing a very
complex process, the characteristics of the filaments are very unstable, and
forming distinct focusing-defocusing cycles, the final filament length
reaches around $30$ m. Under the two conditions of pulse duration$100$ fs
and $500$ fs , the maximum peak intensity is almost equal, while the maximum
plasma density increases from $4.814\times 10^{14}$ cm$^{-3}$ to $%
1.423\times 10^{15}$ cm$^{-3}$, which also indicates that choosing a longer
pulse duration is more appropriate for the simulation of femtosecond laser
pulse propagation in $400$ km orbit. Meanwhile, from the second row of Fig.
2, it can be seen that the propagation laws of the filament in nitrogen are
the same as those in oxygen. However, since the ionization potential of
oxygen is lower than that of nitrogen, it is the easiest to be ionized. The
starting position of the filament generated by the laser pulse in nitrogen
is about 0.53 km delayed compared with that in oxygen. Moreover, the maximum
intensity of the filament ($100$ fs: $2.499\times 10^{12}$ W/cm$^{2};$ $500$
fs: $2.493\times 10^{12}$ W/cm$^{2}$) and the maximum plasma density ($100$
fs: $4.646\times 10^{13}$ cm$^{-3};$ $500$ fs: $1.958\times 10^{14}$ cm$^{-3}
$) are about one order of magnitude lower than those in oxygen ($100$ fs: $%
I_{\max }=1.935\times 10^{13}$ W/cm$^{2},$ $\rho _{e\max }=4.85\times 10^{14}
$ cm$^{-3};$ $500$ fs: $I_{\max }=1.941\times 10^{13}$ W/cm$^{2},$ $\rho
_{e\max }=1.423\times 10^{15}$ cm$^{-3}$) . Therefore, the oxygen component
in the atmosphere is mainly considered in the following discussion.

\subsection{Modulation effect of input power on spaceborne filaments
propagation}

\begin{figure}[tbh]
\begin{center}
\includegraphics[width=3.5 in]{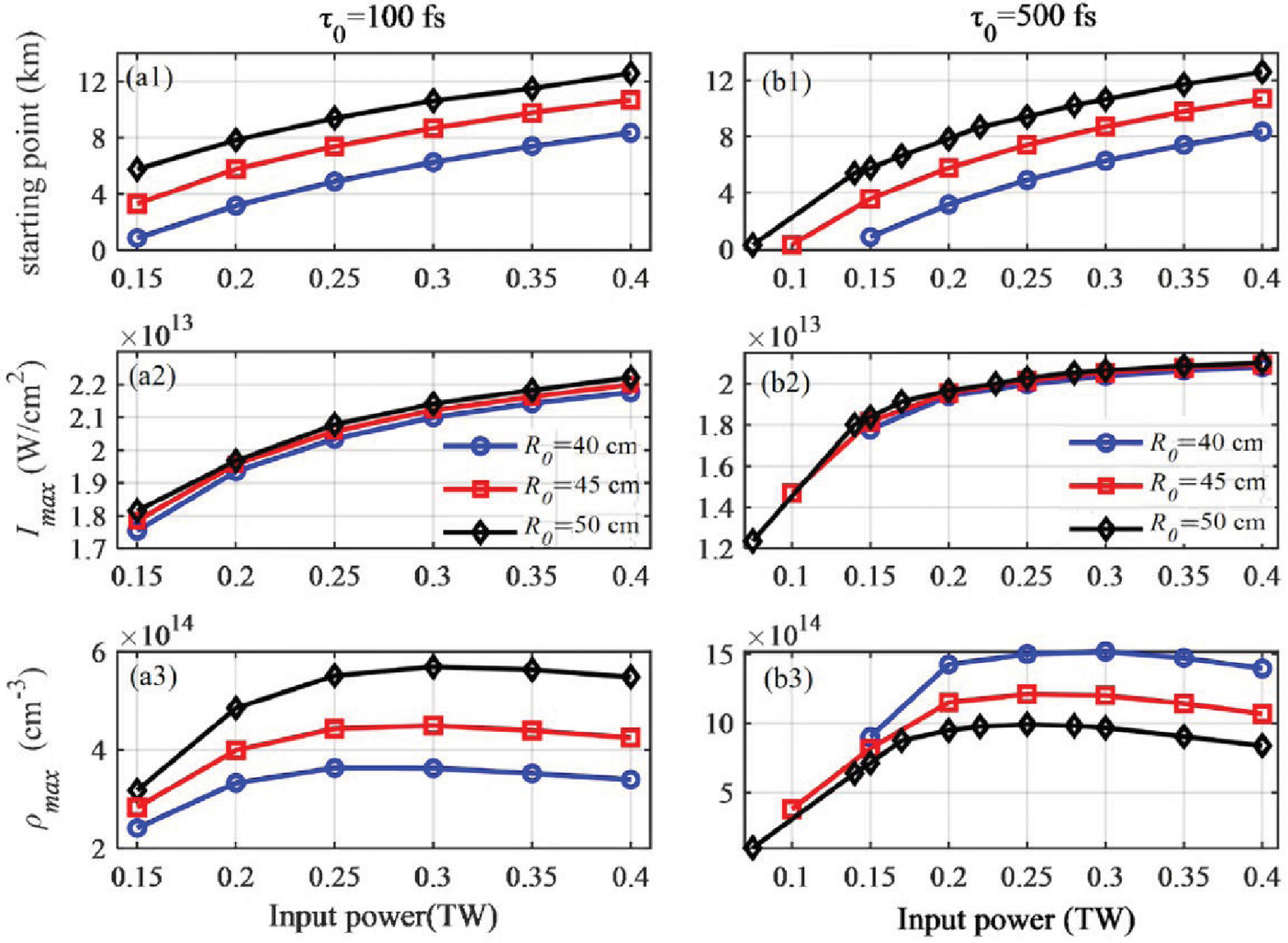}
\end{center}
\par
\vspace{-0.2 in}
\caption{Propagation characteristics of spaceborne laser filaments under
different input powers. Under the condition of the pulse widths $\tau
_{0}=100$ fs (the first column) and $\tau _{0}=500$ fs (the second column),
respectively, the starting positions of laser filaments (a1)(b1), the
maximum values of peak light intensity (a2)(b2), and the maximum peak
plasma density(a3)(b3) vary with different input powers.}
\label{fig3}
\end{figure}

The goal of this paper is to adjust the parameters to generate filaments at
different positions near $10$ km above the ground. When modulating with
input power, in order to find the laws of the propagation characteristics of
space-based filaments, two pulse durations are still used ($\tau _{0}=100$
fs, $500$ fs), and the beam radius is chosen as $40$ cm, $45$ cm and $50$
cm. Fig. \ref{fig3} shows the starting positions of the filaments, the maximum values
of the laser intensity and the plasma density under different input powers.
According to the Marburger semi-empirical formula, the collapse position of
the Gaussian beam is $z_{c}=0.367z_{R}/\sqrt{\left[ \left(
P_{in}/P_{cr}\right) ^{1/2}-0.852\right] ^{2}-0.0291},$ where $%
z_{R}=k_{0}w_{0}^{2}/2$ is the Rayleigh range, and $w_{0}=\sqrt{2}R_{0}$ is
the beam waist width. As the input power $P_{in}$ increases, $z_{c}$
gradually decreases, that is, the starting position of the filament moves Fig.
away from the ground or approaches the space-based laser source, as shown in
\ref{fig3}(a1) and (b1), which is consistent with the formation of the filament
in a uniform atmospheric density. From Fig. \ref{fig3} (a2) and (b2), It can be seen
that, with the increase of input power, the maximum value of the laser
intensity increases monotonically and is not much different at the same
input power. For example, at $\tau _{0}=500$ fs, the peak intensity with a
larger beam radius ($R_{0}=50$ cm, $I_{\max }=2.102\times 10^{13}$ W/cm$^{2}$%
) is slightly greater than that with a smaller beam radius ($R_{0}=40$ cm, $%
I_{\max }=2.08\times 10^{13}$ W/cm$^{2}$), which also leads to the starting
position of the filament with a larger beam radius being closer to the light
source under the same initial power (see Fig. \ref{fig3}(a1) and (b1)). However,
under the same conditions, the generated maximum plasma density shows a
trend of first increasing and then decreasing as the input power increases.
Under the condition of a pulse width, $\tau _{0}=500$ fs, when the input
power is 0.3 TW, the plasma density reaches its maximum value ($40$ cm, $%
1.516\times 10^{15}$ cm$^{-3};$ $45$ cm, $1.2\times 10^{15}$ cm$^{-3};$ $50$
cm, $9.675\times 10^{14}$ cm$^{-3}$), and when the input power continues to
increase, the maximum value of plasma density begins to decrease. This is
because the starting position of the filament is farther from the ground at
this time, and the density of neutral atoms in the air is also smaller,
which in turn reduces the magnitude of the ionized plasma density. For
example, when $P_{in}$ = $0.4$ TW, the maximum plasma density ($40$ cm, $%
1.394\times 10^{15}$ cm$^{-3}$) is 0.08 times lower than that in the case of
$P_{in}$ = $0.3$ TW. Similarly, in the case of shorter pulse width, $\tau
_{0}=100$ fs, there is a similar law, but both the maximum intensity and the
maximum plasma density are lower than those in the case of longer pulse
width, $\tau _{0}=500$ fs. This result is significantly different from the
propagation characteristics of filaments in a uniform atmospheric density
environment as studied in numerous previous researches \cite{Report2007}%
. The numerical simulation is of great significance for the experiment to
provide the appropriate input parameters when the spaceborne filament is
used to detect the composition of pollutants at different positions near the
ground of 10 km.

\subsection{ Effect of Pulse Duration on Space-Based Filament Characteristics%
}

\begin{figure}[tbh]
\begin{center}
\includegraphics[width=2.8 in]{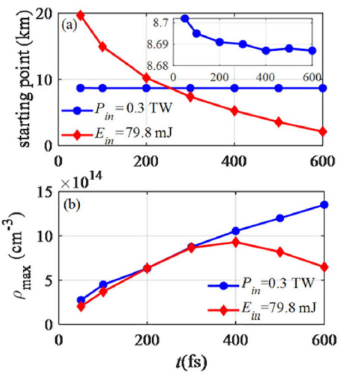}
\end{center}
\par
\vspace{-0.2 in}
\caption{Propagation characteristics of spaceborne laser filaments under the different pulse durations. (a) starting positions of filament and (b) maximum values of peak plasma density vary with the pulse durations at fixed input power $P_{in}=0.3$ TW and fixed input energy $E_{in}=79.8$ mJ.}
\label{fig4}
\end{figure}

The duration of the pulse also has a strong influence on the generation and
propagation of space-based filaments. Fig. \ref{fig4} (a) and (b) present, under the
two conditions of fixed input power (blue circles-solid line) and fixed
input energy (red diamonds-solid line), The starting positions of filament
formation and the maximum plasma density for laser pulses with different
pulse widths when transmitted from a 400 km orbit. It can be seen that the
modulation effect of pulse width on the filament starting position is more
pronounced for fixed input energy than for fixed input power. Because the
input power, $P_{in}=E_{in}/\tau _{0}\sqrt{\pi }$, when the energy is fixed
at 79.8 mJ, as the pulse width increases, the input power decreases. This
results in a longer time required to reach the threshold power for
filamentation, causing a significant delay in the filament starting position
with increasing pulse width, as shown by the red diamonds-solid line in Fig.
\ref{fig4}(a). When the input power is fixed, the pulse width has an insignificant modulation effect on the filament starting position, but it greatly affects the maximum plasma density. As the pulse width increases from $50\text{ fs}$ to $600\text{ fs}$, the maximum plasma density increases from $\rho _{e\max }=2.7615\times 10^{14}
$ cm$^{-3}$ to $\rho _{e\max }=1.3524\times 10^{15}
$ cm$^{-3}$, increased by a factor of 3.9 (see the blue circle-solid line in Fig. \ref{fig4}(b)). Under fixed input energy conditions, when the pulse width increases from 50 fs to 400 fs, although the initial laser intensity (or initial input power) decreases, the filament starting position moves closer to the ground, where the neutral atom density is higher. So, the maximum plasma density also increases. When the pulse width continues to increase, although the neutral atom density continues to rise, the input power decreases,For example, at $\tau_{0} =400\text{ fs}$, $P_{in} = 62.3P_{cr}$, while at $\tau_{0} =500\text{ fs}$, $P_{in} = 50P_{cr}$, which is a 2.5-fold reduction, and the maximum plasma density begins to decrease. Moreover, at a fixed input power of $P_{in} = 0.3\text{ TW}$, the maximum plasma densities produced at different pulse widths are all higher than those under the fixed input energy condition of $E_{in} = 79.8\text{ mJ}$.

\begin{figure}[tbp]
\begin{center}
\includegraphics[width=3.4 in]{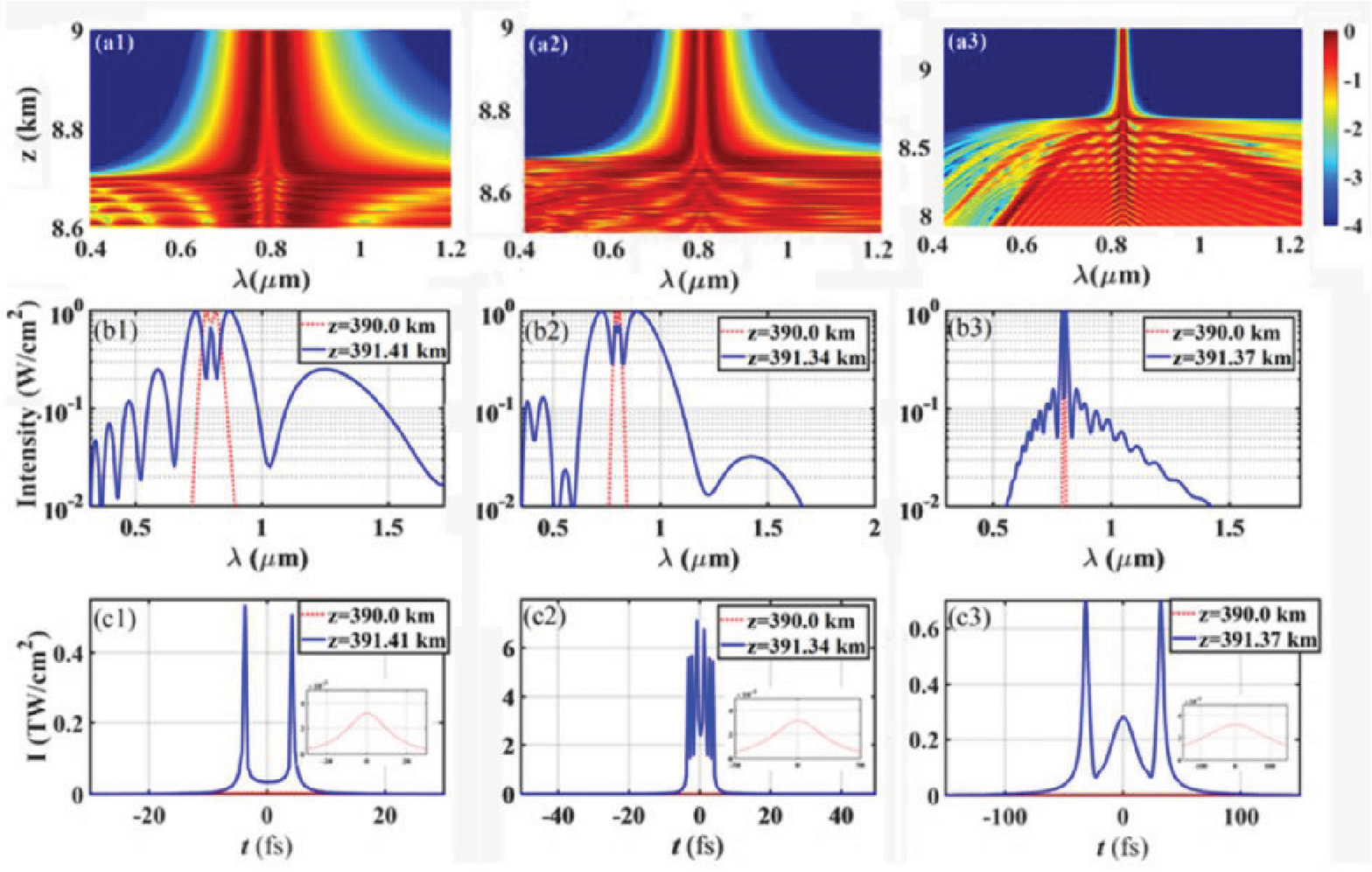}
\end{center}
\par
\vspace{-0.2 in}
\caption{Spectral distribution of intensity and temporal distribution of
on-axis intensity under the different pulse durations. At the pulse
durations $\tau _{0}=50$, $100$ and $500$ fs, (a1)$\sim$(a3)
supercontinuum spectra; (b1)$\sim$(b3) the intensity of the spectra
before the formation of the filament and at filamentation positions; (c1)%
$\sim$(c3) on-axis intensity profiles corresponding to (b1)$\sim$%
(b3), respectively.}
\label{fig5}
\end{figure}

Figure \ref{fig5} presents the intensity spectral distributions and on-axis intensity temporal profiles at a fixed input power of $P_{in} = 0.3\text{ TW}$ for pulse widths of 50 fs, 100 fs, and 500 fs, where the red dashed curves represent the spectra and intensities before filament formation. It can be seen that the laser beam maintains a Gaussian shape (see the insets in Figs. \ref{fig5}(c1)$\sim$(c3)),and the spectrum exhibits very limited broadening on both sides of the central peak. As propagation of the laser beam, the filaments form, the laser pulse splits, and the spectrum broadens dramatically toward both sides. The supercontinuum radiation covers the entire visible range, and the broadening in the long-wavelength direction is also substantial, achieving a broadening of approximately $0.3\sim1.5$ $\mathbf{\mu }$m. Due to the long-distance propagation of the laser beam through the complex atmospheric environment, the instability of the filaments causes severe oscillations in the excited supercontinuum spectrum on both sides of the central wavelength. However, longer pulse durations can effectively suppress pulse modulation instability and splitting. Therefore, at $\tau_{0} =500\text{ fs}$, the oscillation amplitude of the supercontinuum spectrum is smaller than that for shorter pulse durations ($\tau_0 = 50, 100\text{ fs}$). The filament-induced supercontinuum radiation provides a theoretical basis for spaceborne filament-based lidar to detect the species and concentrations of atmospheric pollutants.

\subsection{ Effect of Beam Radius on Space-Based Filament Characteristics%
}

\begin{figure}[!htb]
\begin{center}
\includegraphics[width=2.8 in]{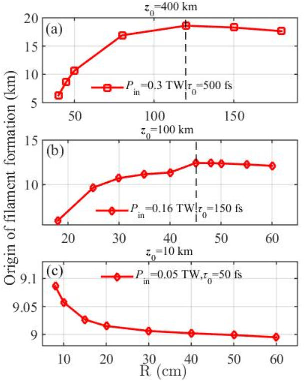}
\end{center}
\par
\vspace{-0.2 in}
\caption{Filament onset position versus beam radius for intense femtosecond laser pulses emitted at various altitudes above the ground. (a) $z _{0}=400$ km; (b) $z _{0}=100$ km; $z _{0}=10$ km.}
\label{fig6}
\end{figure}

Figures \ref{fig6}(a)$\sim$(c) show the starting positions of filament as a function of beam radius for intense femtosecond laser pulses launched from different altitudes above the ground (400 km, 100 km and 10 km). It can be seen that, when the laser beam is emitted from an orbital altitude of 400 km, the relationship between the filament starting position and the beam waist width is non-monotonic. as the beam waist width increases, the starting position first moves closer to the light source and then moves away from it. To understand this result, laser pulses were launched from altitudes of 100 km and 10 km above the ground. It was found that the propagation behavior from 100 km is consistent with that from 400 km (see Fig. \ref{fig6}(b)). Whereas, when the laser pulse propagates from 10 km toward the ground, the starting position of filament moves progressively farther from the light source and closer to the ground as the beam radius increases (see Fig. \ref{fig6}(c)), which consistent with the behavior of laser beams propagating vertically in uniform atmospheric density or near the ground. Therefore, the characteristics of filaments generated by intense laser beams propagating far from the ground will change. This was also qualitatively explained in Ref. \cite{LPR2016}. When the beam radius is small, the beam has already diverged upon entering the nonlinear region, and filaments are eventually formed through the Kerr self-focusing effect, with the filament starting position forming beyond the linear focal point. When the beam radius increases slightly, the beam divergence angle and radius at the entrance to the nonlinear region decrease, thereby increasing the collapse height. When the beam radius is sufficiently large such that the linear focal point lies within the nonlinear region, filaments begin to form before the linear focal point. With further increase of the beam radius, the behavior becomes similar to filament formation in uniform atmospheric density near the ground, and the collapse height decreases.

\begin{figure*}[!htb]
\begin{center}
\includegraphics[width=6.0 in]{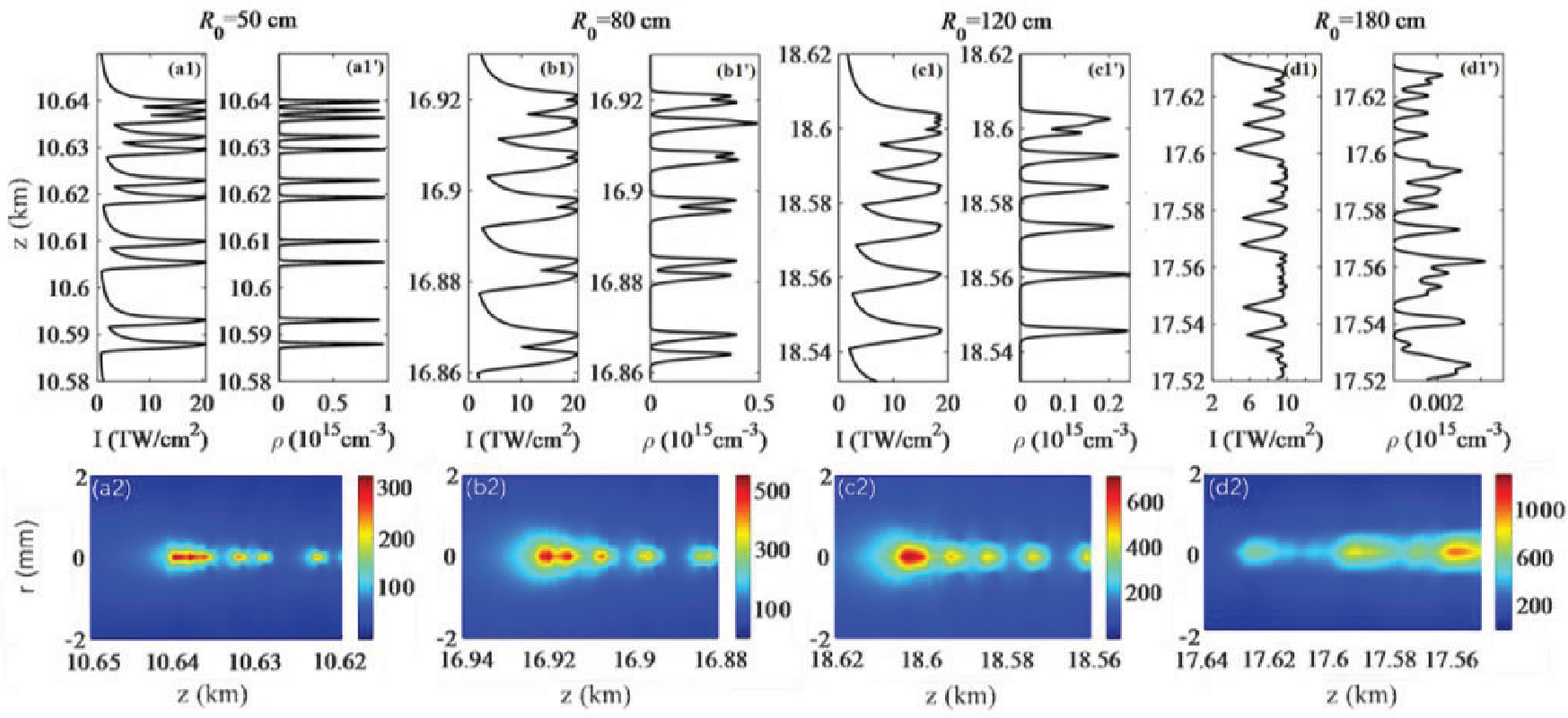}
\end{center}
\par
\vspace{-1.0 in}
\caption{Dependence of filament characteristics on beam radius. (a1)$\sim$(d1) Evolution of peak optical intensity with altitude; (a1')$\sim$(d1') Evolution of peak plasma density with altitude; (a2))$\sim$(d2) Corresponding evolution of the energy flux.}
\label{fig7}
\end{figure*}

Here we can also quantitatively explain the influence of beam radius on long-distance filament propagation characteristics. Fig. \ref{fig7} shows, under the different beam radius, the evolution of peak intensity and peak plasma density (first row) and energy fluence (second row) with altitude for laser pulses propagating from a 400 km Earth orbit with an input power $P_{in} = 0.3\text{ TW}$ and a pulse duration $\tau_0 = 500\text{ fs}$ .
It can be seen that, when the beam radius increases from 50 cm to 80 cm, the maximum laser intensity increases slightly, which consistent with the results in Fig. \ref{fig3}(b2). But, when the beam radius increases to 120 cm, the maximum intensity decreases (50 cm: $I_{max} = 2.06 \times 10^{13}\text{W/cm}^{2}$; 80 cm: $I_{max} = 2.075 \times 10^{13}\text{W/cm}^{2}$; 120 cm: $I_{max} = 1.881 \times 10^{13}\text{W/cm}^{2}$
 ). At this time, the maximum energy fluence ($F(r,z)=\int_{-\infty }^{+\infty }I(r,t,z)dt$) at the filamentation position, i.e., the energy focused per unit area, nevertheless increases, reaching $F_{max} = 308.54, 500.56, and 683.43 \text{mJ/cm}^{2}$, respectively.
 Therefore, when $R_0 = 120$ cm, the filament starting position is closer to the laser source. But, when $R_0 = 180$ cm, the maximum value of energy fluence decreases to $F_{max} = 444.7 \text{mJ/cm}^{2}$, causing the beam collapse position to be farther from the light source (or closer to the ground) than in the $R_0 = 120$ cm case, as shown in Fig. \ref{fig6}(a) and Figs. \ref{fig7}(c2) and (d2). Moreover, the maximum plasma density decreases with increasing beam radius. Particularly, when $R_0 = 180$ cm, the maximum plasma density drops to the order of $10^{12}\text{cm}^{-3}$ (see Fig. \ref{fig7}(d1)). Since the plasma density depends not only on the laser beam intensity but also on the neutral atom density in the atmosphere, the laser beam radius can be effectively utilized to control the position of space-based filaments at different altitudes for pollutant detection.

\section{Conclusion}

\label{conclusion}

This paper theoretically investigates the characteristics of filaments generated by intense femtosecond laser pulses vertically propagating from a Earth orbit of 400 km to the ground. By controlling the input parameters of the laser pulse (input power, pulse duration, and beam radius), the laser beam is produced optical filament at an altitude of approximately 10 km above the ground. It is found that as the input power increases, the starting position of the filament gradually moves away from the ground, and the peak laser intensity increases monotonically. The peak intensity values are comparable for three different beam radius, while the maximum plasma density first increases and then decreases. The influence of pulse duration on the propagation characteristics of spaceborne filaments is discussed under the conditions of fixed input energy and fixed input power. The results show that the modulation effect of pulse duration on the starting position of the filament is more pronounced for fixed input energy than for fixed input power. However, under fixed power, as the pulse width increases from 50 fs to 600 fs, the maximum plasma density increases by a factor of 3.9, and the supercontinuum spectra excited by the filament under different pulse widths cover the entire visible range, achieving a broadening of about $0.3\sim1.5$ $\mathbf{\mu }$m, and the underlying physical mechanism is revealed through temporal dynamics. In addition, the filamentation position is controlled by adjusting the beam radius. As the beam radius increases, the starting position of the filament first moves closer to the laser source and then farther away from it, and a quantitative explanation is provided in terms of peak intensity, peak plasma density, and energy fluence. These results differ from the propagation characteristics of intense laser beams under uniform atmospheric density or near-ground vertical propagation. This study provides an important theoretical basis for spaceborne filament-based lidar in detecting the species and concentrations of atmospheric pollutants.

\section*{CRediT authorship contribution statement}

ZhiFang Feng: Prepared the writing - original draft. KaiTai Yang: Performed the
formal analysis. Xun Liu: Made the writing - review \& editing. Ting Hao: Involved the data curation. Wei Li: Conceived the conceptualization. Yuan Liu: Designed the software and program.

\section*{Declaration of competing interest}

The authors declare that they have no known competing financial interests or
personal relationships that could have appeared to influence the work
reported in this paper.

\section*{Acknowledgments}

This work was financially supported by the National Key Research and
Development Program (12304402), Shanxi Science and Technology Cooperation and Exchange Special Project(grant number 202404041101032).
The numerical calculations in this paper have been done on the
supercomputing system in the Supercomputing Center of University of Science
and Technology of China.



\begin{thebibliography}{99}

\bibitem{Report2007} A.Couairon and A. Mysyrowicz, Femtosecond filamentation in transparent media, Phys. Rep. 441 (2-4) (2007) 47-189.
\bibitem{OL2002} M. Rodriguez, R. Sauerbrey, H. Wille, L. W\"{o}ste, T. Fujii, Y-B. Andr\'{e}, A. Mysyrowicz, L. Klingbeil, K. Rethmeier, W. Kalkner, J. Kasparian, E. Salmon, J. Yu and J-P. Wolf, Triggering and guiding megavolt discharges by use of laser-induced ionized filaments, Opt. Lett. 27 (9) (2002) 772-774.
\bibitem{Science2003} J. Kasparian, M. Rodriguez, G. M\'{e}jean, J. Yu, E. Salmon, H. Wille, R. Bourayou, S. Frey, Y-B. Andr\'{e}, A. Mysyrowicz, R. Sauerbrey, J-P. Wolf and L. W\"{o}ste, White-light filaments for atmospheric analysis , Science 301 (5629) (2003) 61-64.
\bibitem{APB2006} Q. Luo, H. L. Xu, S. A. Hosseini, J.F. Daigle, F. Th\'{e}berge, M. Sharifi and S. L. Chin, Remote sensing of pollutants using femtosecond laser pulse fluorescence spectroscopy, Appl. Phys. B 82 (1) (2006) 105-109.
\bibitem{APB2009} S. L. Chin, H. L. Xu, Q. Luo, F. Th\'{e}berge, W. Liu, J. F. Daigle, Y. Kamali, P. T. Simard, J. Bernhardt, S. A. Hosseini, M. Sharifi, G. M\'{e}jean, A. Azarm, C. Marceau, O. Kosareva, V. P. Kandidov, N. Ak\"{o}zbek, A. Becker, G. Roy, P. Mathieu, J. R. Simard, M. Chateauneuf and J. Dubois, Filamentation ``remote'' sensing of chemical and biological agents/pollutants using only one femtosecond laser source , Appl. Phys. B 95 (1) (2009) 1-12.
\bibitem{NP2010} P. Rohwetter, J. Kasparian, K. Stelmaszczyk, Z. Hao, S. Henin, N. Lascoux, W. M. Nakaema, Y. Petit, M. Quei\textbf{\ss}er, R. Salam\'{e}, E. Salmon, L. W\"{o}ste and J-P. Wolf, Laser-induced water condensation in air , Nat. Photon. 4 (7) (2010) 451-456.
\bibitem{OL2012} J. J. Ju, J. S. Liu, C. Wang, H. Y. Sun, W. T. Wang, X. C. Ge, C. Li, S. L. Chin, R. X. Li and Z. Z. Xu, Laser-filamentation-induced condensation and snow formation in a cloud chamber , Opt. Lett. 37 (7) (2012) 1214-1216.
\bibitem{PRL2007} Y. Liu, A. Houard, B. Prade, S. Akturk, A. Mysyrowicz and V. T. Tikhonchuk, Terahertz radiation source in air based on bifilamentation of femtosecond laser pulses , Phys. Rev. Lett. 99 (13) (2007) 135002.
\bibitem{NPTHZ} J. L. Liu, J. M. Dai, S. L. Chin and X.-C. Zhang, Broadband terahertz wave remote sensing using coherent manipulation of fluorescence from asymmetrically ionized gases, Nature Photonics 4 (9) (2010) 627-631.
\bibitem{PRL2004} S. Skupin, L. Berg\'{e}, U. Peschel, and F. Lederer. Interaction of Femtosecond Light Filaments with Obscurants in Aerosols, Phys. Rev. Lett. 93(2) (2004) 023901 .
\bibitem{laser2025} D. K. Yu , D. W. Li, L. Z. Zhang , B. X. Yan , X. Y. Cai, Y. J. Cai, Z. Q. Hao
, Research progress on evolution and control of femtosecond laser filamentation in turbulence (Invited) Chinese Journal of Lasers 52(19) (2025) 1908009.
\bibitem{Ju2019} J. J. Ju , J. S. Liu, H. Y. Sun, R. X. Li, S. L. Chin, Z. Z. Xu, Physical mechanism and research progress of femtosecond laser based artificial atmospheric modulation. Chinese Journal of Lasers, 46(5) 2019 0508004.
\bibitem{LIU2022} P. F. Qi , W. Q. Qian, L. J. Guo, J. Y. Xue, N. Zhang, Y. Z. Wang, Z. Zhang, Z. L. Zhang, L. Lin, C. L. Sun, L. G. Zhu and W. W. Liu, Sensing with femtosecond laser filamentation. Sensors, 22(18) 2022 7076.
\bibitem{Feng2023} Z. F. Feng, X. Liu, T. Hao, L. N. Liu, W. Li, D. W. Sun, Review on ultra-long distance propagation of femtosecond laser pulses for remote sensing applications, Chinese Journal of Lasers, 50(7) 2023 0708003.
\bibitem{OL1995} A. Braun, G. Korn, X. Liu, D. Du, J. Squier and G. Mourou, Self-channeling of high-peak power femtosecond laser pulses in air , Opt. Lett. 20 (1) (1995) 73-75.
\bibitem{JOSAB2005} R. Bourayou, G. M\'{e}jean, J. Kasparian, M. Rodriguez, E. Salmon, J. Yu, H. Lehmann, B. Stecklum, U. Laux, J. Eisl\"{o}ffel, A. Scholz, A. P. Hatzes, R. Sauerbrey, L. W\"{o}ste and J-P. Wolf, White-light filaments for multiparameter analysis of cloud microphysics , J. Opt. Soc. Am. B 22 (2) (2005) 369-377.
\bibitem{APL2007} P. B\'{e}jot, L. Bonacina, J. Extermann, M. Moret, J. P. Wolf, R. Ackermann, N. Lascoux, R. Salam\'{e}, E. Salmon, J. Kasparian, L. Berg\'{e}, S. Champeaux, C. Guet, N. Blanchot, O. Bonville, A. Boscheron, P. Canal, M. Castaldi, O. Hartmann, C. Lepage, L. Marmande, E. Mazataud, G. Mennerat, L. Patissou, V. Prevot, D. Raffestin and J. Ribolzi, 32 TW atmospheric white-light laser, Appl. Phys. Lett. 90 (15) (2007) 151106.
\bibitem{Zhang2008} L. W. Zhang , C. Lin, L. Xin, J. Y. Gao, New remote sensing system: white-light lidar. High Power Laser and Particle Beams, 20(10) (2008) 1603-1607.
\bibitem{Yue2010} S. Y. Yue, C. Lin, J. Y. Gao, Development and application of white light lidar, Journal of Atmospheric and Environmental Optics, 5(1) (2010) 1-13.
\bibitem{Spaceborne2025} J. Bolcek, M. B. A. Gibril, J. Veverka,\v{S}. Sloboda, R. Mar\v{s}\'{a}lek and T. G\"{o}tthans, Spaceborne LiDAR systems: evolution, capabilities, and challenges , Sensors 25 (12) (2025) 3696.
\bibitem{LPR2016} I. Dicaire, V. Jukna, C. Praz, C. Mili\'{a}n, L. Summerer and A. Couairon, Spaceborne laser filamentation for atmospheric remote sensing , Laser Photonics Rev. 10 (3) (2016) 481-493.
\bibitem{JGR2002} J. M. Picone, A. E. Hedin, D. P. Drob and A. C. Aikin, Nrlmsise-00 empirical model of the atmosphere: statistical comparisons and scientific issues , Journal of Geophysical Research 107 (A12) (2002) 1468.
\bibitem{OC2006} A. Couairon, M. Franco, G. M\'{e}chain, T. Olivier, B. Prade and A. Mysyrowicz, Femtosecond filamentation in air at low pressures: part I: theory and numerical simulations, Opt. Commun. 259 (1) (2006) 265-273.
\bibitem{Liuxun2022} X. Liu, W. Li, Z. F. Feng, Y. Liu, W. H. Ren, D. W. Sun, Simulation of femtosecond laser propagation in orbit for remote sensing applications, Spacecraft Recovery \& Remote Sensing 43 (4) (2022) 78-88.

\end{thebibliography}
\end{document}